\documentclass[pdflatex,sn-basic]{sn-jnl}
\usepackage[T1]{fontenc}
\usepackage[utf8]{inputenc}
\usepackage{lmodern}
\usepackage{microtype}
\usepackage{graphicx}
\usepackage{amsmath,amssymb}
\usepackage{booktabs}
\usepackage{xcolor}
\usepackage[title]{appendix}
\usepackage{enumitem}
\usepackage{placeins}
\setlist{topsep=4pt,itemsep=1pt,parsep=0pt,leftmargin=*}

\newcommand{\tablecurated}{%
Prebid.js & 730 & 330 & 159 & 48.2 & 0.52 [0.30, 0.92] & 0.69 & 0.174 [0.005, 0.283] & 0.199 \\
Prebid Server (Go) & 304 & 20 & 3 & 15.0 & 0.91 [0.86, 0.95] & 0.93 & 0.019 [0.000, 0.041] & 0.013 \\
OpenTelemetry & 322 & 50 & 2 & 4.0 & 0.82 [0.76, 0.87] & 0.82 & 0.004 [0.000, 0.015] & 0.003 \\
Telegraf & 373 & 12 & 0 & 0.0 & 1.00 [1.00, 1.00] & 1.00 & 0.000 [0.000, 0.000] & 0.000 \\
Home Assistant & 1,804 & 212 & 8 & 3.8 & 0.90 [0.88, 0.92] & 0.90 & 0.002 [0.000, 0.005] & 0.004 \\
ActiveMerchant & 259 & 12 & 1 & 8.3 & 0.96 [0.93, 0.99] & 0.97 & 0.004 [0.000, 0.012] & 0.004 \\
Superset & 79 & 2 & 0 & 0.0 & 0.98 [0.92, 1.00] & 0.98 & 0.000 [0.000, 0.000] & 0.000 \\
Auth.js & 107 & 3 & 1 & 33.3 & 0.97 [0.92, 1.00] & 0.98 & 0.011 [0.000, 0.046] & 0.015 \\
Segment & 164 & 3 & 0 & 0.0 & 0.98 [0.95, 1.00] & 0.98 & 0.000 [0.000, 0.000] & 0.000 \\
RudderStack & 207 & 13 & 0 & 0.0 & n/a & n/a & n/a & n/a \\
n8n & 323 & 18 & 0 & 0.0 & 0.98 [0.96, 1.00] & 0.98 & 0.000 [0.000, 0.000] & 0.000 \\
Airbyte & 764 & 35 & 1 & 2.9 & 0.95 [0.92, 0.97] & 0.95 & 0.000 [0.000, 0.000] & 0.000 \\
LlamaIndex & 633 & 77 & 1 & 1.3 & n/a & n/a & n/a & n/a \\
LangChain & 51 & 24 & 0 & 0.0 & n/a & n/a & n/a & n/a \\
Apache Camel & 726 & 208 & 8 & 3.8 & 0.83 [0.79, 0.87] & 0.83 & 0.004 [0.000, 0.011] & 0.005 \\
coreboot & 699 & 270 & 4 & 1.5 & 0.85 [0.81, 0.89] & 0.85 & 0.003 [0.000, 0.008] & 0.003 \\
U-Boot & 1,648 & 666 & 6 & 0.9 & 0.91 [0.88, 0.93] & 0.91 & 0.001 [0.000, 0.004] & 0.002 \\
\midrule
Other 16 pooled & 8,463 & 1,625 & 35 & 2.2 & 0.90 [0.88, 0.91] & 0.90 & 0.002 [0.001, 0.004] & 0.003 \\
}
\newcommand{\tableraw}{%
Prebid.js & 771 & 385 & 171 & 44.4 & 0.47 [0.29, 0.81] & 0.64 & 0.170 [0.014, 0.272] & 0.192 \\
Prebid Server (Go) & 324 & 40 & 4 & 10.0 & 0.84 [0.79, 0.89] & 0.86 & 0.020 [0.003, 0.041] & 0.016 \\
OpenTelemetry & 314 & 69 & 4 & 5.8 & 0.76 [0.70, 0.81] & 0.77 & 0.007 [0.000, 0.019] & 0.006 \\
Telegraf & 389 & 33 & 5 & 15.2 & 0.94 [0.92, 0.97] & 0.96 & 0.013 [0.003, 0.026] & 0.013 \\
Home Assistant & 1,847 & 270 & 27 & 10.0 & 0.87 [0.85, 0.89] & 0.88 & 0.006 [0.003, 0.010] & 0.009 \\
ActiveMerchant & 259 & 20 & 3 & 15.0 & 0.94 [0.90, 0.97] & 0.95 & 0.008 [0.000, 0.020] & 0.008 \\
Superset & 81 & 3 & 0 & 0.0 & 0.96 [0.91, 1.00] & 0.96 & 0.000 [0.000, 0.000] & 0.000 \\
Auth.js & 111 & 8 & 3 & 37.5 & 0.92 [0.86, 0.97] & 0.95 & 0.030 [0.000, 0.073] & 0.033 \\
Segment & 164 & 7 & 1 & 14.3 & 0.96 [0.91, 0.99] & 0.96 & 0.006 [0.000, 0.019] & 0.006 \\
RudderStack & 208 & 15 & 0 & 0.0 & n/a & n/a & n/a & n/a \\
n8n & 324 & 25 & 1 & 4.0 & 0.96 [0.94, 0.98] & 0.96 & 0.000 [0.000, 0.000] & 0.000 \\
Airbyte & 770 & 79 & 14 & 17.7 & 0.88 [0.84, 0.91] & 0.89 & 0.007 [0.001, 0.015] & 0.011 \\
LlamaIndex & 633 & 84 & 3 & 3.6 & n/a & n/a & n/a & n/a \\
LangChain & 51 & 36 & 1 & 2.8 & n/a & n/a & n/a & n/a \\
Apache Camel & 746 & 290 & 56 & 19.3 & 0.76 [0.72, 0.80] & 0.80 & 0.039 [0.020, 0.063] & 0.044 \\
coreboot & 703 & 380 & 11 & 2.9 & 0.72 [0.67, 0.77] & 0.73 & 0.011 [0.003, 0.020] & 0.010 \\
U-Boot & 1,711 & 951 & 13 & 1.4 & 0.81 [0.78, 0.84] & 0.81 & 0.002 [0.000, 0.005] & 0.003 \\
\midrule
Other 16 pooled & 8,635 & 2,310 & 146 & 6.3 & 0.84 [0.82, 0.85] & 0.85 & 0.009 [0.007, 0.012] & 0.010 \\
}
\newcommand{\tablescript}{%
Prebid.js & 385 & 171 & 44.4 & 369 & 160 & 43.4 & 330 & 159 & 48.2 \\
Prebid Server (Go) & 40 & 4 & 10.0 & 31 & 4 & 12.9 & 20 & 3 & 15.0 \\
OpenTelemetry & 69 & 4 & 5.8 & 59 & 2 & 3.4 & 50 & 2 & 4.0 \\
Telegraf & 33 & 5 & 15.2 & 22 & 1 & 4.5 & 12 & 0 & 0.0 \\
Home Assistant & 270 & 27 & 10.0 & 239 & 20 & 8.4 & 212 & 8 & 3.8 \\
ActiveMerchant & 20 & 3 & 15.0 & 16 & 2 & 12.5 & 12 & 1 & 8.3 \\
Superset & 3 & 0 & 0.0 & 2 & 0 & 0.0 & 2 & 0 & 0.0 \\
Auth.js & 8 & 3 & 37.5 & 7 & 2 & 28.6 & 3 & 1 & 33.3 \\
Segment & 7 & 1 & 14.3 & 7 & 1 & 14.3 & 3 & 0 & 0.0 \\
RudderStack & 15 & 0 & 0.0 & 13 & 0 & 0.0 & 13 & 0 & 0.0 \\
n8n & 25 & 1 & 4.0 & 23 & 0 & 0.0 & 18 & 0 & 0.0 \\
Airbyte & 79 & 14 & 17.7 & 63 & 6 & 9.5 & 35 & 1 & 2.9 \\
LlamaIndex & 84 & 3 & 3.6 & 80 & 1 & 1.2 & 77 & 1 & 1.3 \\
LangChain & 36 & 1 & 2.8 & 26 & 1 & 3.8 & 24 & 0 & 0.0 \\
Apache Camel & 290 & 56 & 19.3 & 220 & 22 & 10.0 & 208 & 8 & 3.8 \\
coreboot & 380 & 11 & 2.9 & 290 & 5 & 1.7 & 270 & 4 & 1.5 \\
U-Boot & 951 & 13 & 1.4 & 743 & 7 & 0.9 & 666 & 6 & 0.9 \\
\midrule
Other 16 pooled & 2,310 & 146 & 6.3 & 1,841 & 74 & 4.0 & 1,625 & 35 & 2.2 \\
}
\newcommand{\tablecohorts}{%
Before 1.0 & 111 & 20 (18\%) & 30 (27\%) & 61 (55\%) \\
1.0 to 3.0 & 155 & 41 (26\%) & 44 (28\%) & 70 (45\%) \\
3.0 to 5.0 & 115 & 57 (50\%) & 31 (27\%) & 27 (23\%) \\
5.0 or later & 35 & 33 (94\%) & 0 (0\%) & 2 (6\%) \\
}
\newcommand{\tablechecks}{%
\pjs{} & 135 of 327 (41.3\%) & 153 of 281 (54.4\%) & 6 of 49 (12.2\%) \\
Other software, 14 projects & 15 of 547 (2.7\%) & 12 of 104 (11.5\%) & 13 of 585 (2.2\%) \\
Firmware, 2 projects & 9 of 927 (1.0\%) & 6 of 641 (0.9\%) & 4 of 295 (1.4\%) \\
\midrule
Other 16 & 24 of 1,474 (1.6\%) & 18 of 745 (2.4\%) & 17 of 880 (1.9\%) \\
}
\newcommand{\tablereleases}{%
1.0 & 2017-12-07 & 106 & 61 & 58 & 58 & 0 & 3 & 0 & 34 & 87 \\
3.0 & 2019-12-11 & 231 & 81 & 35 & 81 & 0 & 0 & 0 & 48 & 42 \\
4.0 & 2020-07-23 & 246 & 2 & 1 & 0 & 0 & 0 & 2 & 0 & n/a \\
5.0 & 2021-06-10 & 305 & 143 & 47 & 141 & 0 & 2 & 0 & 71 & 71 \\
7.0 & 2022-06-08 & 276 & 4 & 1 & 0 & 0 & 3 & 1 & 1 & 1280 \\
8.0 & 2023-06-14 & 325 & 4 & 1 & 0 & 0 & 2 & 2 & 0 & n/a \\
9.0 & 2024-06-13 & 385 & 9 & 2 & 2 & 1 & 2 & 4 & 1 & 5 \\
10.0 & 2025-07-01 & 437 & 9 & 2 & 0 & 0 & 5 & 4 & 1 & 119 \\
11.0 & 2026-03-12 & 473 & 3 & 1 & 1 & 0 & 1 & 1 & 0 & n/a \\
12.0 (branch) & n/a & 557 & 86 & 15 & 0 & 81 & 5 & 0 & n/a & n/a \\
}
\newcommand{\tablereturns}{%
Update to the release or its rules & 21 & 29 & 48 & 98 \\
Restore of the deleted code & 0 & 6 & 9 & 15 \\
Submitted as a new adapter & 6 & 9 & 14 & 29 \\
Other & 7 & 4 & 0 & 11 \\
\midrule
All returns & 34 & 48 & 71 & 153 \\
By someone who had committed to the adapter & 22 & 28 & 33 & 83 \\
By one of the 30 most active committers & 0 & 3 & 3 & 6 \\
Median days to return & 87 & 42 & 71 & 61 \\
}
\newcommand{\tablerule}{%
3.0 old functions, 26 Aug 2019 & 98 & 17 & 79 & 55 & 38 & 0 & 43 \\
5.0 advertiser domains, 12 Nov 2020 & 254 & 98 & 127 & 137 & 39 & 31 & 86 \\
5.0 listed by name, 23 Apr 2021 & 186 & 51 & 118 & 87 & 39 & 25 & 74 \\
}
\newcommand{\tablepresence}{%
1.0 & 2 of 3 & 32 of 55 & 3 of 4 & 31 of 54 \\
3.0 & 8 of 8 & 40 of 73 & 9 of 9 & 39 of 72 \\
5.0 & 19 of 23 & 52 of 118 & 23 of 29 & 48 of 112 \\
\midrule
All project removals & 29 of 34 & 124 of 249 & 35 of 42 & 118 of 241 \\
}
\newcommand{\tablemodel}{%
Active: a small commit in the year before & 7.7 & 3.6 to 16.7 \\
Live \pbs{} adapter, same bidder code & 6.1 & 2.0 to 18.9 \\
Named in an archived ads.txt file & 1.8 & 0.8 to 3.8 \\
Age at removal, per doubling of days + 1 & 0.9 & 0.7 to 1.2 \\
Lines at removal, per doubling of lines + 1 & 0.6 & 0.4 to 0.9 \\
}
\newcommand{\tableheads}{%
Prebid.js (raw) & \texttt{prebid/Prebid.js} & 2026-12-21 & \texttt{fe358c698514} & 557 \\
Prebid.js (curated) & \texttt{prebid/Prebid.js} & 2026-12-20 & \texttt{3ecf139227c4} & 557 \\
Prebid Server (Go) & \texttt{prebid/prebid-server} & 2026-12-07 & \texttt{4b3fd2ac66fb} & 288 \\
OpenTelemetry & \texttt{open-telemetry/} & 2026-12-19 & \texttt{18dde85a6112} & 249 \\
 & \texttt{opentelemetry-collector-contrib} & & & \\
Telegraf & \texttt{influxdata/telegraf} & 2026-12-15 & \texttt{d90e59ab2b90} & 361 \\
Home Assistant & \texttt{home-assistant/core} & 2026-12-21 & \texttt{e9d82199c065} & 1,604 \\
ActiveMerchant & \texttt{activemerchant/active\_merchant} & 2026-10-22 & \texttt{a0214be588f1} & 242 \\
Superset & \texttt{apache/superset} & 2026-12-21 & \texttt{d95e71050a45} & 78 \\
Auth.js & \texttt{nextauthjs/next-auth} & 2026-07-22 & \texttt{a1a16a5a7780} & 106 \\
Segment & \texttt{segmentio/analytics.js-integrations} & 2026-12-16 & \texttt{e66577408909} & 158 \\
RudderStack & \texttt{rudderlabs/rudder-transformer} & 2026-12-21 & \texttt{436c367bb0a4} & 193 \\
n8n & \texttt{n8n-io/n8n} & 2026-12-21 & \texttt{e491fa5d7a0d} & 300 \\
Airbyte & \texttt{airbytehq/airbyte} & 2026-12-21 & \texttt{588a7478610f} & 705 \\
LlamaIndex & \texttt{run-llama/llama\_index} & 2026-12-16 & \texttt{7735c135639c} & 552 \\
LangChain & \texttt{langchain-ai/langchain} & 2026-12-21 & \texttt{8cc973391548} & 16 \\
Apache Camel & \texttt{apache/camel} & 2026-12-20 & \texttt{1bbaefb12028} & 512 \\
coreboot & \texttt{coreboot/coreboot} & 2026-12-20 & \texttt{9723bb546f0a} & 334 \\
U-Boot & \texttt{u-boot/u-boot} & 2026-12-18 & \texttt{901903cd4124} & 773 \\
}

\newcommand{\pjs}{Prebid.js}
\newcommand{\pbs}{Prebid Server}

\newcounter{bodyfigure}
\newcounter{bodytable}

\begin{document}

\title[Counting Deleted Prebid.js Plugins as Gone]{Counting Deleted Prebid.js Plugins as Gone Misreads Their Survival}

\author*{\fnm{Prashant} \sur{Chaudhary}}\email{prashant@prashantchaudhary.com}

\affil{\orgname{Independent researcher}, \orgaddress{\city{Santa Clara}, \state{California}, \country{USA}}. ORCID 0009-0001-1980-109X}

\abstract{A survival curve that ends a component's life at its first removal treats deleted as gone. I tested that reading on the git histories of 17 projects that keep modules in their own repository. In 16 of them it is safe. Of 1,625 removals, 35 (2\%) were followed by a return, and at age five the share of modules never removed and the share in the tree are 0.3 points apart. It fails in \pjs{}, the open-source library that runs header-bidding ad auctions in the browser. There 159 of 330 plugin removals (48\%) were followed by a return, and of the 416 plugins that can be followed to age five, 36.3\% had never been removed while 61.5\% were in the library. With no curation the return shares are 44\% and 6\%. Three major releases carry the result. Each deleted plugins that had not been updated to its rules, and 50\% to 59\% of those came back. The deletions had been announced, yet only 17 of the 98 plugins that broke a version 3.0 rule met it by the release. Why modules elsewhere stay out is open. Among removals for a missed rule, 54\% were followed by a return in \pjs{}, 12\% in the other software projects and 1\% in firmware. A study of a project's own tree can check its exposure by counting how many modules have been removed and are back at the age it reports.}


\maketitle

\section{Introduction}\label{sec:intro}

On 10 June 2021 the \pjs{} maintainers merged version 5.0. One commit deleted 143 of the 305 bid adapters on the main line, 47\% of the library's connections to the exchanges and other bidders that compete for ad space on web pages. Firms had written those adapters because they wanted their bids in the auction. Almost all of them were gone for one reason, which was that nobody had updated them to the new release's rules. Then they started coming back. Forty were back within three months and 71 have returned to date, and 57 of the 71 returns describe themselves as an update to version 5.0 or a restore of the deleted code.

They had been deleted and they were not gone. A survival curve that ends at the first removal has no place for that, and ending a life at the first disappearance is how studies of code smells and debt comments have done it \citep{tufano2017smells,maldonado2017satd}. Such a curve follows each component to one event, so a \pjs{} adapter that came back after two months counts the same as one that never did. Of the 416 adapters old enough to follow for five years, 36.3\% got to their fifth birthday without being removed, and 61.5\% were in the library on that day. Both numbers are right. The misreading is to take the first for the second, and nothing in it warns a reader that they are 25 points apart.

I have known \pjs{} for years. My teams have used it to run header bidding. When I used automated tools (Section~\ref{sec:ai}) to read its history commit by commit, I found that three releases had each deleted a large share of the adapters, and that about half of those came back. I wanted to know whether every plugin ecosystem behaves this way, so I counted sixteen others.

I expected a general problem. Many projects keep vendor code in their own tree and delete it when it breaks their rules. OpenTelemetry removes unmaintained exporters, Home Assistant removes integrations that scrape websites, Apache Camel drops dozens of components around a major release, and U-Boot removed the boards that missed a published deadline for its driver model. If removed modules come back there too, every first-exit curve built on those histories can be misread the same way.

\begin{figure}[!t]
  \centering
  \includegraphics[width=\linewidth]{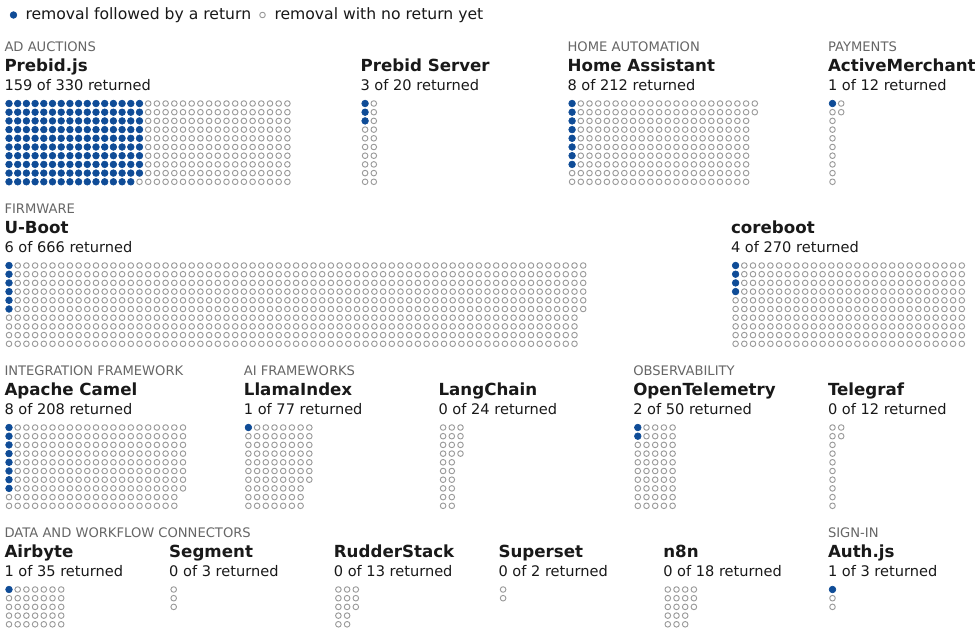}
  \caption{Every curated removal in the 17 ecosystems, one dot each. In \pjs{} 159 of 330 removals were followed by a return. In the other 16 together 35 of 1,625 were.}
  \label{fig:dots}
\end{figure}

They rarely do (Figure~\ref{fig:dots}). Across the 16 others, 35 of 1,625 removals were followed by a return, and at age five the two readings are 0.3 points apart. The return rate in \pjs{} is more than twenty times theirs. That makes it the case that exposes the error. In the other 16 a study could treat deleted as gone and lose almost nothing.

A vendor with business at stake has a reason to come back, and a reader who knows the trade may find these returns unsurprising. The curve misses them whether or not they were expected. Nor is a return assured. Of the 142 deletions that hit an adapter someone had worked on in the past year, 40 have had no return. Among removals for a missed rule, 54\% were followed by a return in \pjs{} and 12\% in the other software projects (Section~\ref{sec:rq4}). Whether deleted means gone has to be counted.

\bmhead{Method} A script builds one event table per ecosystem from the first-parent history of its default branch. An exit is the commit that removes a module's last file, and a return is a later commit that brings the same module back. Renames, restructures and additions that were backed out are treated as artifacts. For each ecosystem I estimate survival to the first exit with Kaplan-Meier and the probability of being in the tree with an Aalen-Johansen model that lets modules return, and I call the difference at five years the \emph{return gap}. Its intervals come from resampling modules in groups that left in the same commit, because one release can remove a hundred at once. The study is exploratory, and Section~\ref{sec:selection} gives the order in which I chose the ecosystems and why.

\bmhead{Scope} I study in-tree ecosystems, where the modules live in the host project's repository. Removal and return are both commits in one history there, so a script can date both and no one has to decide how long a silence means the end. The 17 ecosystems hold 9,193 modules and 1,955 removals after curation.

The paper answers four questions.
\begin{description}
\item[RQ1] How often do removed modules return in in-tree ecosystems? (Section~\ref{sec:rq1})
\item[RQ2] How far does first-exit survival fall below the probability of being in the tree? (Section~\ref{sec:rq2})
\item[RQ3] In \pjs{}, where and how do removed adapters return? (Section~\ref{sec:rq3})
\item[RQ4] Which measured differences between the ecosystems narrow the contrast, and who comes back inside \pjs{}? (Section~\ref{sec:rq4})
\end{description}

The main contribution is a measurement. Lasting without a removal and being in the tree are separate quantities in any model that lets a component return, and I found no earlier measurement of the distance between them in a project's own tree. By a plain count at age five it is 25 points in \pjs{} and 0.3 in the other 16 ecosystems together. The evidence is a comparison of removal and return across 17 in-tree ecosystems, built by one pipeline. For \pjs{} I show that the whole distance comes from three releases, who came back after them and how fast, and that announcing a deletion left most of the adapters it threatened unchanged until the release. I also show that the contrast survives equal follow-up, other rules for what counts as the same module, and comparisons at equal reason for removal, activity and size. The event tables and scripts are released with the paper. Appendix~\ref{app:concentration} reports how concentrated \pjs{}'s adapter code is by brand and by the firm whose code an adapter runs.

\section{Background}\label{sec:background}

\subsection{In-tree module ecosystems}

Some software projects accept modules for outside products and services into their own repository instead of a separate registry. The project reviews each module, ships it in its own releases and decides when it goes. An outside author gains distribution and loses control of the module's fate. The 17 ecosystems differ in who writes the modules and what a removal means. In \pjs{} and \pbs{} the modules are bid adapters written by exchanges, demand platforms and ad networks. In OpenTelemetry Collector contrib and Telegraf they are receivers, exporters and similar plugins, many written by monitoring vendors. Home Assistant integrations connect devices and services and are mostly written by users. Nine vendor-integration monorepos (ActiveMerchant, Superset, Auth.js, Segment, RudderStack, n8n, Airbyte, LlamaIndex and LangChain) hold connectors to payment gateways, databases, identity providers, marketing tools and model providers. coreboot and U-Boot hold board support for hardware. Apache Camel is an integration framework, and its components connect to message brokers, databases and cloud services.

\subsection{Prebid}

\begin{figure}[!tp]
  \centering
  \includegraphics[width=\linewidth]{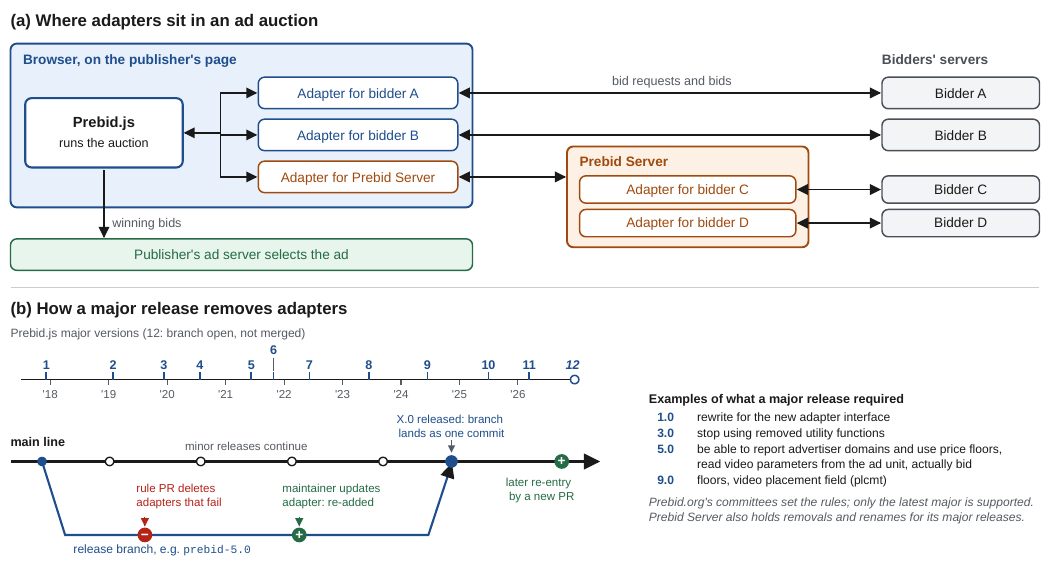}
  \caption{How Prebid works. (a) Where adapters sit. \pjs{} calls bidders A and B through adapters in the browser and sends the requests for C and D to \pbs{}, which calls them through its own adapters and returns their bids. The winning bids go to the publisher's ad server, which selects the ad. (b) How a \pjs{} major release removes adapters. Rule changes land on a release branch, adapters that fail are deleted there, and the branch lands on the main line as one commit. Price floors are minimum bids.}
  \label{fig:background}
\end{figure}

When a web page loads an ad slot, many exchanges may want to bid for it. Header bidding runs an auction among them before the page calls its ad server. Prebid is an open-source header-bidding project governed by Prebid.org. \pjs{} runs the auction in the browser, and \pbs{} runs it on a server (Figure~\ref{fig:background}a). A bidder joins the auction by contributing an adapter that translates between Prebid and its own servers. The adapter lives in the Prebid repository, and the bidder maintains it under the project's published module rules \citep{prebidmodulerules}. Publishers assemble their copy of \pjs{} from the adapters in a given version \citep{prebiddownload}, so an adapter missing from a release is missing from every stock build of it. A publisher can still compile in a private copy.

\pjs{} major releases change the interface that adapters implement or the rules they must meet. Version 1.0 introduced a new adapter interface \citep{prebid1936}. Version 3.0 removed utility functions that older adapters still called \citep{prebid4580}. Version 5.0 required adapters to be able to report the advertiser domains of their bids, among other rules \citep{prebid6999}. Each release was prepared on a branch, adapters that had not been updated were deleted there, and the branch landed on the main line as one commit (Figure~\ref{fig:background}b). A bidder whose adapter was deleted could update it and submit it again. Versions 1.0, 3.0 and 5.0 each deleted more than 60 adapters this way, and those three merges are called \emph{purges} here.

\section{Related work}\label{sec:related}

\bmhead{Component survival}
\citet{businge2010evolution,businge2012survival} followed Eclipse third-party plug-ins across platform releases and tied their survival to their use of unstable platform interfaces. Theirs is the closest setting to a \pjs{} major release, since a new platform version decides which plug-ins still work. The Eclipse plug-ins lived outside the platform's repository, so the platform could break one without deleting it, where an incompatible \pjs{} adapter is deleted. \citet{samoladas2010survival} applied survival analysis to the duration of open-source projects, and \citet{valiev2018pypi} modeled which PyPI projects stay active. \citet{lin2023wordpress} studied how WordPress and its plugins change together, and \citet{rosa2026obsidian} how Obsidian's plugin community builds and maintains its plugins. I found no survival study of in-tree modules that counts how many removed ones return.

\bmhead{Lifetimes inside the code}
Survival analysis is also used on smaller units. \citet{tufano2017smells} end a code smell's life at the first commit in which their detector no longer finds it, and \citet{maldonado2017satd} end a debt comment's life at the first version of the file without it. Both then fit Kaplan-Meier curves. \citet{gurov2026line} describes ten ways to mismeasure the life of a line of code, and \citet{rahman2026survival} show that measurement choices can decide whether agent-written code appears to outlast human code. An element that comes back is on neither list, and Gurov notes that his miner does not record lines that reappear unchanged in the same file. \citet{kamiya2011skips} showed that code fragments do vanish in one revision and appear again in a later one. I measure what that does to a survival estimate, for whole modules.

\bmhead{Dormancy and revival}
Researchers who study abandonment have found that it often ends. \citet{avelino2019abandonment} found that 128 of 315 abandoned GitHub projects survived because new core developers took them over. \citet{zerouali2025dormant} followed npm packages into dormancy and back out of it, and \citet{malviyathakur2026grave} did the same for scientific software, where moving the inactivity cutoff from one month to 36 cuts the count of abandoned projects by more than half. \citet{miller2025npm} studied how projects respond when an npm dependency is abandoned. These studies infer an end mostly from silence and have to choose how long a silence counts. In a project's own tree the end is a commit and so is the return, so both can be counted without a cutoff.

\bmhead{Exit that can be undone}
\citet{calefato2022comeback} study core open-source developers who go inactive and may come back, and treat a break as a state a developer can leave. I make the same move for code. Package archives also remove and readmit. CRAN archives packages that fail its checks and takes them back under the same name. In two years from November 2022 it archived 2,719 packages and unarchived 1,541, and its maintainers note that some authors ignore deadlines and resubmit when it suits them \citep{hornik2026cran}. Debian can drop a package from its testing distribution for a release-critical bug and lets it migrate back from unstable once the bug is fixed and the other conditions hold \citep{debiandevref}. The maintenance burden behind those removals has been studied through CRAN's package checks, dependencies across CRAN and GitHub, and incompatibilities among Debian packages \citep{claes2014cran,decan2016cran,claes2015debian}. These archives show that \pjs{} is not the only place where removal is provisional. They sit outside this comparison because their unit is a released version of a package, which its author develops somewhere else. The unit here is a path in the host project's own development history.

\bmhead{Forced migration}
A \pjs{} major release is an interface change with a penalty. \citet{robbes2012deprecation} and \citet{sawant2018reaction} measured how clients react when an interface is deprecated, \citet{mcdonnell2013android} measured how slowly Android clients take up new interfaces, and \citet{kula2018update} found that many systems leave outdated dependencies in place. \citet{bogart2016break} compared how Eclipse, CRAN and npm decide who pays for a breaking change. In \pjs{} the vendor pays, and the bill arrives as a deletion. \citet{cogo2021deprecation} studied the milder form, in which npm packages are marked deprecated and stay available.

\bmhead{Removal by the platform}
App stores and extension stores remove software and sometimes see it come back. \citet{wang2018removed} studied apps removed from Google Play. \citet{lin2021iosremoved} followed more than a million apps removed from the iOS App Store and found that some were relaunched, about 57\% of those within 10 days. \citet{hsu2024chrome} saw popular Chrome extensions disappear from the store and reappear, and \citet{moreno2026vet} measured how long infringing extensions stay before the store acts. \citet{pinckney2023npmfollower} counted deleted npm package versions. In a store the removal takes down a listing. In the ecosystems studied here it deletes the code from the host project, and I follow what that does to survival estimates and compare it across projects.

\bmhead{In-tree vendor code and ecosystem comparison}
Linux device drivers are vendor code kept in a project-governed tree. \citet{padioleau2006collateral} showed how a core interface change forces collateral edits in the drivers that depend on it, and \citet{passos2015scattering} studied how features scatter across the kernel. \citet{godfrey2000evolution} and \citet{israeli2010linux} studied the growth of Linux as a whole, and \citet{german2016linuxgit} followed how its commits travel through many repositories before they reach the main one. In Linux the developer who changes an interface usually fixes the drivers. In \pjs{} the vendor has to port its own adapter. \citet{zhang2021openstack} studied how companies take part in OpenStack, another project where vendors contribute code to a shared codebase. For comparison across ecosystems I follow the example of \citet{decan2019ecosystems}, who measured seven packaging ecosystems side by side, and of \citet{mens2014ecological}, who argued for studying software ecosystems with the tools of ecology.

\bmhead{Header-bidding measurement}
Measurement work on header bidding studies traffic and deployment. \citet{pachilakis2019waterfalls} crawled sites to measure adoption, partners and latency. \citet{aqeel2020lore} measured auctions from real users' browsers. \citet{smith2026eids} followed extended user identifiers in bid traffic, and \citet{sekowski2026dialects} measured how adapters' requests conform to OpenRTB, the message format for bid requests. In earlier work I tested open-source video ad clients against the VAST 4.3 specification, from the requests they send, and found that they diverge on the duties other companies rely on to count ads \citep{chaudhary2026vast}. Here I study the adapters' code history, which none of these works examines.

\bmhead{Mining perils}
\citet{bird2009perils} and \citet{kalliamvakou2014perils} catalog the hazards of mining git and GitHub. Renames, squash merges, reverts and release branches all bear on how modules are dated and on whether a module that reappears is the one that left.

\section{Data and method}\label{sec:method}

\begin{table}[!tb]
\centering
\small
\caption{Terms used in the paper.}
\label{tab:terms}
\begin{tabular}{@{}lp{0.71\linewidth}@{}}
\toprule
Term & Meaning \\
\midrule
Module & A unit in the host's tree for one outside product, service or device, such as a bid adapter, an exporter, a connector or a board \\
Exit & The commit that removes a module's last file from the main line \\
Return & A later main-line commit that brings the same module back \\
Artifact & A disappearance that is no removal, such as a rename, a restructure or the backing out of a new addition \\
Purge & One of the three \pjs{} merges, for 1.0, 3.0 and 5.0, that each deleted more than 60 adapters \\
Curated table & Modules followed through renames, with artifacts taken out \\
Raw screen & Every file key a path rule matches, counted by script with no labels; reported in Table~\ref{tab:script} and Appendix~\ref{app:raw} \\
Project removal & An exit the host project decided, for a missed rule or a dead module \\
First-exit survival & Share of modules not yet removed for the first time by a given age \\
Survival to a final exit & Share of modules not yet removed for good by a given age, judged at the head date \\
In-tree probability & Probability that a module is in the tree at a given age, returns included \\
Return gap & In-tree probability minus first-exit survival, at five years unless stated \\
\bottomrule
\end{tabular}
\end{table}

\looseness=-1 This is an exploratory study of behavior. I did not know what removal looked like in these projects until I saw their histories laid out as data, and several counting rules changed as the data came in. A changed rule was applied to every ecosystem it could affect. I set the rules for the third and fourth rounds of ecosystems and for the activity test shortly before the counts they govern, each in response to what the earlier counts had shown. Everything else was found by looking.

I wanted the repositories to carry the result. No one person can read 17 of them commit by commit, so I used tools to read the histories and to structure them into event tables under rules I decided. Whether a file was deleted, whether it came back and how long that took are read from git by a script, and Section~\ref{sec:rq1} gives the return share that way for every ecosystem. The curated tables add judgment about which disappearances are real and which newcomer is the old module, so I show the two side by side. Labels for why a module left describe the removals. The one comparison that uses them says so.

\subsection{Choosing the 17 ecosystems}\label{sec:selection}

The order in which I chose the ecosystems matters for judging the comparison, so it is given in full. \pjs{} came first, as the case that raised the question, with \pbs{} beside it. \pbs{} exists in Go and in Java, and most of their removals are the same decisions, so the Go version stands for both. The Java version would give 4 returns in 23 removals where Go has 3 in 20, and nearly the same return gap (0.020 against 0.019). OpenTelemetry Collector contrib and Telegraf came next, chosen for opposite removal policies. OpenTelemetry marks components unmaintained and removes them within months, while Telegraf keeps deprecated plugins for years. I added Home Assistant because scoping showed removed integrations visibly coming back there. That choice favors finding returns outside \pjs{}, and works against my result.

For the third round I looked for ecosystems built the way \pjs{} is, and set the inclusion rule before counting any return. It asks for vendor-specific modules whose presence earns the vendor business, a removal rule the vendor can meet, at least 100 modules and five years of history in the tree, and no advertising. Nine candidates came from documentation and directory layout, and all nine were counted. Five met every criterion on that reading (ActiveMerchant, Auth.js, Segment, n8n and Airbyte), although their histories turned out to hold few removals for a missed rule. Superset falls short on size, RudderStack and LlamaIndex on age, and LangChain on both. I report them as supplementary cases, without a five-year estimate where fewer than 20 modules are observed that long. coreboot and U-Boot formed the fourth round, chosen before counting because their removal rules are deadlines that a board's maintainer can meet and their trees are where board support is shared. Both rules are part of the dataset. Firmware boards are hardware support and age differently from connectors to a live service, so I show the two projects as a group of their own.

Apache Camel came last, after the other 16 were counted. Its components connect to outside services, and dozens of them go in the run-up to a major release. No other project I know outside advertising comes closer to the \pjs{} release pattern.

\subsection{From commits to events}

\looseness=-1 Each repository was cloned without file contents, and a script read the first-parent history of its default branch as of 21 December 2026, which is the sequence of commits the main line itself went through. One path rule per ecosystem maps files to module keys, and a key is present while at least one matching file exists. Every exit is dated at the first-parent commit that removes the module from the main line, and its reason comes from the side-branch commit that deleted it. Age counts from the day a module first matches the path rule, so a layout change older than the rule makes a module look younger than it is. For Home Assistant, whose layout changed in 2019, each integration is traced back to its first file. Its older integrations join the estimates at the age they had when the layout changed. Adds and deletes are netted within each commit, so a commit that moves a module from one file to another produces no exit. Replaying the events reproduces the module set at the head of every repository exactly. Appendix~\ref{app:heads} lists the head commits.

The raw screen that results treats all 17 ecosystems alike, and it counts renames and helper folders as if they were removals. The curated tables take those out. For \pjs{}, \pbs{}, OpenTelemetry, Telegraf and Home Assistant the event tables follow a module through its renames. For the other 12 every exit was classified and the real ones kept (Section~\ref{sec:reasons}). Numbers in the text come from the curated tables unless stated otherwise.

\subsection{Exit reasons and artifacts}\label{sec:reasons}

Exit reasons come from the commit message and, where the commit links a pull request, from the pull request's description, after stripping templates and page boilerplate. In the 11 screened ecosystems ordered rules assign a reason, and I used the tools of Section~\ref{sec:ai} to label, one at a time, the exits the rules could not settle. First, 82 keys that are not modules were taken out, mostly shared vendor folders in U-Boot and generated index files. That left 1,571 exits. A check of all the labels with other large language models changed 59 of them, 21 between removal and artifact, and moved the count of real removals from 1,143 to 1,132. Going through the returns then showed that nine of the 1,132 are artifacts the rules had missed, which leaves the 1,123 used here. In Apache Camel each of the 290 raw removals has its own label, and 33 helper modules are left out by name. The dataset has the labels, the subject lines of the commits and the titles of the pull requests. It leaves out the pull-request descriptions, which name people.

The return types in Section~\ref{sec:rq3} come from keyword rules on the subject line of the returning commit. Four commits whose subject lines say too little are coded from the pull request and marked in the script.

Two rules decide what counts as the same module. A new module that is merged and then backed out was never really removed, so that is an artifact. A removal that is itself reversed is a removal and a return. When a project gives an old name to a different implementation, I count the newcomer as a module of its own, which happened after ten removals in Camel and one in Airbyte. In \pjs{} the same bidder sometimes comes back with a rewritten adapter. I count that as a return, because the bidder is what a publisher looks for, and Section~\ref{sec:rq1} gives the result without those cases.

\looseness=-1 When an artifact is followed by the same module coming back, both events drop out. When it is not, the module is censored at that date, because its history continues under a name the tables do not follow.

\subsection{Estimates}\label{sec:estimates}

Every module is a history of intervals in and out of the tree, on a clock that starts when the module enters. I estimate three quantities.

\emph{First-exit survival} is the Kaplan-Meier estimate \citep{kaplan1958} that ends a module's life at its first exit. It is what a study that ignores returns would report.

\looseness=-1 \emph{In-tree probability} comes from a model with three states: never removed, removed, and back in the tree. A module that is back can be removed again. The probability of being in the tree is the sum of the first and the third. It is estimated with the Aalen-Johansen estimator \citep{aalen1978,putter2007tutorial}, which remains valid for state probabilities when the process is not Markov, as long as censoring is independent \citep{datta2001validity}. That property matters here, because returns cluster in the first months after a removal. The censoring condition holds less well. Nearly all censoring is the calendar, since observation stops on 21 December 2026, so the modules with short histories are the ones that entered late. In \pjs{} those adapters never met a purge. The pooled curves therefore mix adapters that lived through the purges with adapters that did not, and I read them next to a count that needs no such assumption.

\emph{Survival to a final exit} counts an exit only if the module has not returned by the head date. It uses the future to classify the past, and recent exits have had less time to be reversed, so I keep it as a second reading of the same data.

The return gap is in-tree probability minus first-exit survival. Both are computed on the same modules at every age, so the gap equals the probability that a module has been removed and is back, and it is zero when nothing returns. Exits in a mass release are not independent, so all intervals come from a cluster bootstrap \citep{field2007bootstrapping} with 2,000 draws. A cluster is the set of modules whose first exit is the same commit, and a module that never left is a cluster of one. A module drawn into a sample brings its later exits with it. I show an estimate at a horizon only where at least 20 modules are still in the tree without a removal.

The plain count takes no model. Among the modules that can be followed from entry to their fifth birthday, it counts how many were never removed, how many were out, and how many had been removed and were back.

\subsection{Use of AI tools}\label{sec:ai}

I relied on Claude Opus (Anthropic) to search the literature and help draft the text. I also used it to write the scripts that read the repositories and computed the counts, and to help with the labeling in Section~\ref{sec:reasons}. I chose the question and the scope, decided the counting rules, and reviewed and edited the text. I take full responsibility for the content of this paper.

\section{RQ1: How often removed modules return}\label{sec:rq1}

\begin{tableorg}[!t]
\centering
\footnotesize
\caption{Curated tables, all 17 ecosystems. Exits are real removals, and returned counts exits followed by a return of the same module. The five-year columns give first-exit survival, in-tree probability, the return gap, the first and the third with 95\% cluster-bootstrap intervals, and the gap measured with survival to a final exit. n/a marks fewer than 20 modules still unremoved and observed at five years. A gap of 0.000 with an interval of zero width means that no module was back in the tree after a removal at age five.}
\label{tab:curated}
\setlength{\tabcolsep}{1.5pt}%
\begin{tabular*}{\linewidth}{@{\extracolsep{\fill}}lrrrrrrrr@{}}
\toprule
& & & & & \multicolumn{4}{c}{At five years} \\
\cmidrule(l){6-9}
Ecosystem & Modules & Exits & Returned & \% & \shortstack[r]{First-exit\\survival} & \shortstack[r]{In\\tree} & \shortstack[r]{Return\\gap} & \shortstack[r]{Final-exit\\gap} \\
\midrule
\tablecurated
\bottomrule
\end{tabular*}
\end{tableorg}

In \pjs{}, 159 of 330 removals were followed by a return, a share of 48\%. Some adapters were removed more than once. The 330 removals hit 275 adapters, and 135 of those came back at least once, which is 49\%. In the other 16 ecosystems together 35 of 1,625 removals were followed by a return, or 2.2\% (95\% interval 1.5 to 3.0). Table~\ref{tab:curated} gives all 17. Among ecosystems with at least 20 removals, the next highest share after \pjs{} is \pbs{}, with 3 in 20.

\begin{tableorg}[!t]
\centering
\footnotesize
\caption{The return share under three amounts of curation. Script only counts every key the path rule matches, with no labels. Published rules drop two groups by pattern, keys that are back the same day, and removals whose commit subject announces a revert or a restructuring such as a move, a rename or a split. Curated is Table~\ref{tab:curated}.}
\label{tab:script}
\setlength{\tabcolsep}{1.5pt}%
\begin{tabular*}{\linewidth}{@{\extracolsep{\fill}}lrrrrrrrrr@{}}
\toprule
& \multicolumn{3}{c}{Script only} & \multicolumn{3}{c}{Published rules} & \multicolumn{3}{c}{Curated} \\
\cmidrule(lr){2-4}\cmidrule(lr){5-7}\cmidrule(l){8-10}
Ecosystem & Exits & Returned & \% & Exits & Returned & \% & Exits & Returned & \% \\
\midrule
\tablescript
\bottomrule
\end{tabular*}
\end{tableorg}

The contrast does not come from the curation (Table~\ref{tab:script}). With no labels at all \pjs{} stands at 44\% and the other 16 at 6.3\%. Two published patterns, one for modules that are back the same day and one for commits that announce a move or a revert, bring the others to 4.0\% and leave \pjs{} at 43\%. Curation lowers the others further, mostly by following modules that moved or handed their name to a successor. Apache Camel shows why that matters. Its raw count has 56 returns in 290 removals, but 35 of the 56 are components that moved between folders or were put straight back, and 13 are new implementations under an old name. Eight are the same component coming back.

\begin{table}[!tb]
\centering
\footnotesize
\setlength{\tabcolsep}{4pt}
\caption{Two checks on the return share. The first column counts only removals with at least a year of history after them, and only returns within that year. The other two split all curated removals by whether the project's stated reason was a missed interface or rule.}
\label{tab:checks}
\begin{tabular}{lrrr}
\toprule
& & \multicolumn{2}{c}{Returned to date, by reason for removal} \\
\cmidrule(l){3-4}
& Returned within a year & Missed a rule & Any other \\
\midrule
\tablechecks
\bottomrule
\end{tabular}
\end{table}

Nor does it come from follow-up or from what counts as the same module. An old removal has had longer to be reversed than a recent one, so Table~\ref{tab:checks} gives every removal the same year. The shares are 41\% and 1.6\%. If the 32 \pjs{} returns that were submitted as new adapters are counted as new modules, 127 of 330 removals were followed by a return (38\%). If the 11 newcomers under an old name in Camel and Airbyte are counted as returns, the other 16 have 46 in 1,625 (2.8\%).

Apache Camel is the project most like \pjs{} in how it removes, and I expected a second case there. Version 3.0 removed 49 components over 13 months, 42 of them marked deprecated first, and none returned. The work toward 4.0 moved Camel to Java 17 and Jakarta EE and removed 42 components in 37 commits between January and July 2023. Six came back, all of them among the 23 that had carried no deprecation notice, and most of them once the library behind the component supported the new platform. But four of the six were back before 4.0 was tagged in August, so the finished release had them. Of the 38 components missing from 4.0, two have returned since. Camel mostly repaired its cuts before it shipped. \pjs{} shipped without the adapters and took them back afterward.

The two firmware projects hold 936 of the 1,625 removals. Ten of those boards came back. The nine vendor-integration monorepos hold 187 removals and 4 returns. Home Assistant, which I had picked because integrations seemed to return there, brought back 8 of 212.

The returns outside \pjs{} are also a mixed group. Of the 14 in the 11 screened ecosystems, five are removals that were themselves reversed within four months. Three are returns of another kind, such as ActiveMerchant adding a new Adyen gateway two years after the old one left. The remaining six look like \pjs{}, in that a module was removed for missing a rule and came back once it met it. Auth.js dropped its Atlassian provider with OAuth 1.0 and reintroduced it with OAuth 2. LlamaIndex removed its Cognee integration for failing tests and took it back four days later. Four U-Boot boards (lwmon5, openrd, zipitz2 and the Aries MCVEVK) were removed because they had not been converted to a newer board interface or had no active maintainer, and were restored after conversion.

\section{RQ2: What ignoring returns does to survival}\label{sec:rq2}

\begin{figure}[!tb]
  \centering
  \includegraphics[width=\linewidth]{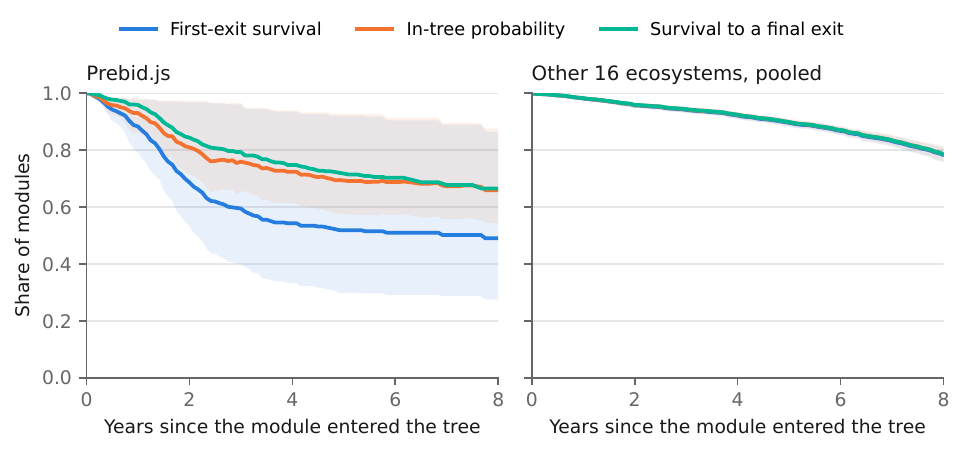}
  \caption{Three readings of the same histories. The blue line is first-exit survival, the orange line the in-tree probability, and the green line survival to a final exit. Shaded bands are 95\% cluster-bootstrap intervals for the first two. The interval for the difference between the two is in Figure~\ref{fig:gaps}. On the right the three lines nearly coincide.}
  \label{fig:curves}
\end{figure}

Start with a plain count. \pjs{} has 416 adapters that can be followed from entry to age five. By then 151 had never been removed (36\%), 160 were out (38\%), and 105 had been removed and were back in the library (25\%). So 36.3\% had lasted without a removal, and 61.5\% were there, 25 points more. The other ecosystems have 3,934 such modules, all from the 13 projects with five years of history to follow, and 10 of them had been removed and were back (0.3\%). Under the stricter rule for new submissions the \pjs{} figures are 37.0\% and 57.5\%.

\begin{figure}[!tb]
  \centering
  \includegraphics[width=0.92\linewidth]{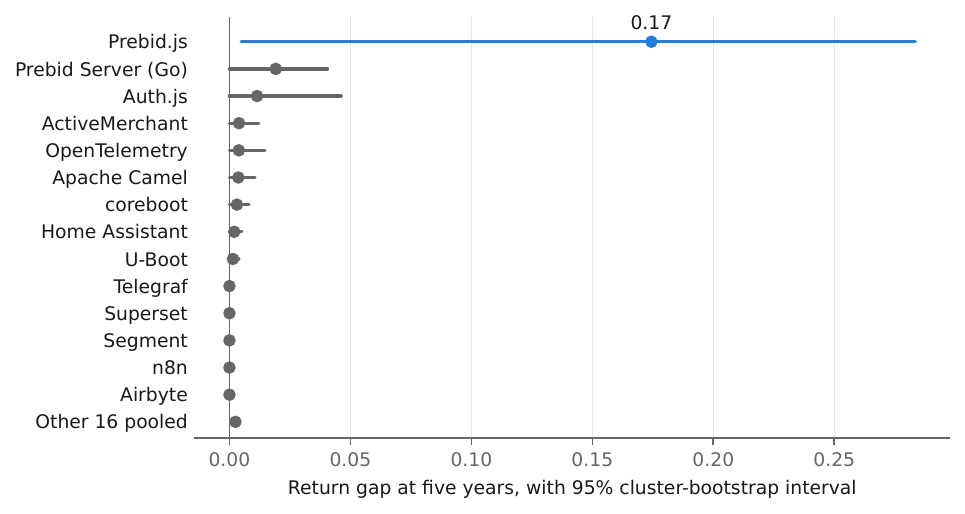}
  \caption{The return gap at five years in the 14 ecosystems with at least 20 modules observed that long, and in the 16 others pooled. The pooled row includes the three ecosystems with no five-year estimate of their own.}
  \label{fig:gaps}
\end{figure}

A survival model uses the younger modules as well. In \pjs{} it puts first-exit survival at 0.52 and the in-tree probability at 0.69. Both are higher than the count and the gap between them is smaller, 17 points against 25, because the model mixes two groups with different histories. Among the 381 adapters that entered before 5.0 it gives 0.31 and 0.59, a gap of 0.28. Among the 349 that entered later it gives 0.95 for both and no gap. The pooled numbers fall between the two and describe neither, so for \pjs{} I would quote the count. In the 16 other ecosystems the choice of reading hardly matters (Figure~\ref{fig:curves}, right). Pooled, first-exit survival at five years is 0.90 and the in-tree probability exceeds it by 0.002 (0.001 to 0.004). The count agrees, with 90\% never removed. Airbyte is where count and model differ most, at 87\% and 0.95, because its older connectors were removed more often than its newer ones. Taken one at a time, 13 of the 16 have enough modules at five years for an estimate, and the largest return gap is 0.019, in \pbs{} (Figure~\ref{fig:gaps}). No interval outside \pjs{} reaches 0.05. The largest upper limit belongs to Auth.js, whose estimate rests on a single return.

In \pjs{} the two readings part within the first two years. The modeled return gap at five years is 0.174. Measured with survival to a final exit the gap is 0.199. First-exit survival says how likely an adapter is to get through five years without being removed. The in-tree probability says how likely it is to be in the library at that age. A study that gives the first number and lets readers take it for the second is off by 25 points on the count and by 17 on the model.

The \pjs{} gap comes from three commits. Of the 105 adapters that were back at age five, 104 had last been removed in one of them. Leave out the adapters first removed by version 1.0, 3.0 or 5.0, one release at a time, and the gap is 0.154, 0.151 or 0.097. The smallest of those is still about five times the largest gap elsewhere. Leave out all three groups and it is 0.005, which is where the other ecosystems are. The cluster bootstrap gives 0.005 to 0.283 for the same reason. About one draw in twenty contains none of the three commits and shows almost no gap, and that sets the lower limit. The raw screen gives a gap of 0.170 in \pjs{} and at most 0.039 in the others (Appendix~\ref{app:raw}).

\begin{table}[!tb]
\centering
\small
\caption{\pjs{} adapters at age five, by the release before which they entered the library. Only adapters that can be followed for five years are counted.}
\label{tab:cohorts}
\begin{tabular}{lrrrr}
\toprule
Entered & Adapters & Never removed & Removed and back & Out \\
\midrule
\tablecohorts
\bottomrule
\end{tabular}
\end{table}

The gap also belongs to a period (Table~\ref{tab:cohorts}). In each of the three groups that entered before 5.0, 27\% to 28\% had been removed and were back at age five. None of the 35 that entered with 5.0 or later and have reached that age were. Nothing like the three purges has reached the main line since, so these numbers describe the library's past and are no forecast for an adapter submitted today.

\section{RQ3: Where and how \pjs{} adapters return}\label{sec:rq3}

\begin{table}[!tb]
\centering
\footnotesize
\setlength{\tabcolsep}{4pt}
\caption{Removals at \pjs{} major releases. Live is the number of adapters on the day before. Rule means removed for missing the new interface or a rule, dead means the project judged the adapter unused or its endpoint gone, firm means the bidder's own decision. Dates are UTC. Releases 2.0 and 6.0 removed none. Version 12.0 is prepared on a branch and had not been merged on 21 December 2026, so its removals are in no other number in this paper unless the text says so.}
\label{tab:releases}
\begin{tabular}{lcrrrrrrrrr}
\toprule
& & & & & \multicolumn{4}{c}{Reason} & & Median \\
\cmidrule(lr){6-9}
Release & Date & Live & Removed & \% & Rule & Dead & Firm & Unstated & Returned & days \\
\midrule
\tablereleases
\bottomrule
\end{tabular}
\end{table}

The three purges account for nearly everything (Table~\ref{tab:releases}). Versions 1.0, 3.0 and 5.0 removed 61, 81 and 143 adapters, and 34, 48 and 71 of them came back. The share was between 50\% and 59\% each time. Those 153 returns are all but 6 of the 159 in the project's history. The other majors removed 31 adapters between them, mostly at the bidder's request or without a stated reason, and three came back.

Return is quick when it happens. Of the removals the project decided, 33\% were reversed within 90 days and 46\% within a year. The median return took 61 days. Each percentage here is a share of removals, since 37 adapters were deleted in more than one purge.

\begin{table}[!tb]
\centering
\small
\caption{The 153 returns after versions 1.0, 3.0 and 5.0, by what the returning commit says and by who wrote it. An author counts as having committed to the adapter before only on an exact match of email address, which undercounts people who changed addresses.}
\label{tab:returns}
\begin{tabular}{lrrrr}
\toprule
& 1.0 & 3.0 & 5.0 & All \\
\midrule
\tablereturns
\bottomrule
\end{tabular}
\end{table}

Table~\ref{tab:returns} shows what came back. Ninety-eight of the 153 returning commits describe an update of the adapter to the new release or to a rule it introduced, and 15 more restore the removed code. At least 83 were written by someone who had already committed to that adapter. The 30 email addresses with the most commits to the rest of the project account for 6. So the core team did little of this work, and more than half of it came from people who had worked on the adapter before.

Little of that work is visible before the deletion. For 149 of the 153 returns the oldest commit that the returning pull request kept can be dated. It is older than the deletion in 10 cases, from the same day in one, and younger in 138. The median is 40 days after the deletion, and from that commit to the merge took a median of 12 more. Three further pull requests were opened before the release's own, although their dated commits are later or missing. That makes 13 returns of 153 with public work before the adapter was gone. The count is approximate, because squashing hides early work, an old commit can predate the port, and a bidder may have started in private.

\begin{table}[!tb]
\centering
\footnotesize
\caption{Adapters that broke an announced rule, and where they stood at the release and a year later. Each group is every adapter in the library that broke the rule on the day of the notice, and none leaves the count, so met it, in but missing it and out add up to the group. The April 2021 list named 190 adapters, four of which already met the rule. A few adapters that met the 5.0 rule were deleted too.}
\label{tab:rule}
\setlength{\tabcolsep}{2.5pt}
\begin{tabular}{lrrrrrrr}
\toprule
& & \multicolumn{2}{c}{At the merge} & \multicolumn{4}{c}{A year after the merge} \\
\cmidrule(lr){3-4}\cmidrule(l){5-8}
Rule and date of notice & Adapters & \shortstack[r]{Met it the\\day before} & Deleted & Met it & \shortstack[r]{Of these,\\deleted first} & \shortstack[r]{In but\\missing it} & Out \\
\midrule
\tablerule
\bottomrule
\end{tabular}
\end{table}

Most adapters that broke a new rule were not ready when the release came, although the project had said what would happen. In October 2019 it wrote that an adapter using a dropped function ``will be removed from the 3.0 branch'' and asked for compliant code by 1 November \citep{prebid3post}. In April 2021 it listed 190 adapters by name and warned that they risked not being ported to 5.0 \citep{prebid6650}. I took one rule from each release, to stop calling six old functions at 3.0 and to report advertiser domains at 5.0. A script found every adapter that broke the rule on the day of the notice and read it again just before the merge and a year after it (Table~\ref{tab:rule}).

At 3.0, 17 of the 98 adapters met the rule before the merge, 15 weeks after the functions were listed. At 5.0, 98 of 254 did, 30 weeks after the first notice, and among the adapters on the April list 51 of 186. The rest of the updating came late. A year after 3.0, 55 of the 98 met the rule, and 38 of those had been deleted and come back. At 5.0 it was 137 of 254, with 39 deleted first. An adapter that is late to a purge has nearly always been deleted by the time it is ready, so the last count describes how these returns came about. It does not show that the deletion prompted them.

The reading is a text match. At 3.0 it agrees with what the project did, since every adapter that was in the library a year later met the rule. At 5.0 it is looser. Twenty-six adapters were never deleted and still don't name the field a year later. Five of them hand on a metadata object from their server that could carry the domains. For the other 21 I cannot tell an exception from something the match misses. The two rules come from two releases of one project, and there is no such reading for the other 16.

The change was usually small. The version that came back differed from the deleted one by a median of about 65 lines, and about one in five was nearly identical to it. That describes the adapters that returned. Longer adapters returned less often (Section~\ref{sec:inside}), so the ones that stayed out may have needed more.

Version 12.0 shows the other kind of removal. Its branch deletes 86 of 557 adapters, and none of them for missing a new rule. The project audited its adapters for signs of life \citep{prebid16146}, and I classify 81 of the deletions as dead adapters on that evidence, for example because the auction host no longer resolves. The other five go at the bidder's request or after a merger. In size the batch matches version 3.0. In kind it resembles the cleanups at OpenTelemetry and coreboot. If those 86 exits are counted as if the branch had merged on 20 December 2026, five-year first-exit survival falls from 0.52 to 0.44, the in-tree probability from 0.69 to 0.63, and the return gap between them moves from 0.174 to 0.187.

\section{RQ4: What narrows the contrast, and who comes back}\label{sec:rq4}

I looked at seven differences that could set \pjs{} apart. Four can be measured across the ecosystems, and none of the four closes the distance. Three cannot be tested with these 17 projects, for reasons given below. The section then looks inside \pjs{}.

\subsection{Differences that can be measured}

\bmhead{The reason for removal} \pjs{} removes modules mostly for missing a rule, and a missed rule can be put right where a dead service cannot. Table~\ref{tab:checks} splits every removal that way, using the labels of Section~\ref{sec:reasons}. This matters more than anything else I tried. In \pjs{} 54\% of the removals for a missed rule were followed by a return and 12\% of the others. In the 14 other software projects it was 12\% and 2\%. So a missed rule goes with a return outside \pjs{} too, and the \pjs{} share is still more than four times theirs. The firmware projects remove for missed rules more than anyone, in 641 of 936 cases, and 6 of those came back.

\bmhead{The owner's activity at removal} A module whose owner was still working on it should be likelier to come back. A module counts as active at removal if a commit touching at most three modules had touched it in the year before its exit. This was counted on the raw screen in all 17 ecosystems. In \pjs{}, 56\% of active exits returned against 32\% of inactive ones (112 of 200 and 59 of 185). In the other 16 pooled, 9.7\% did against 3.6\% (100 of 1,035 and 46 of 1,275). Taken one at a time, active modules returned more often in 11 of the 16, less often in three, and two had no returns at all. An inactive \pjs{} adapter was still more than three times as likely to return as an active module elsewhere. OpenTelemetry (99\% active at removal), Airbyte (77\%) and Home Assistant (73\%) remove more active modules than \pjs{} does (52\%) and get few back.

\bmhead{The size of the module} A \pjs{} adapter is usually one small file, with a median of about 154 lines at removal, and most modules elsewhere are directories. Perhaps an adapter returns because there is little to bring back. Within bands of similar size the contrast stays. Of the removed modules with at most 100 lines, 42 of 90 returned in \pjs{}, 6 of 124 in the other software projects and 1 of 116 in the firmware projects. From 101 to 200 lines the counts are 76 of 157, 7 of 106 and 1 of 111. Among modules of more than 400 lines the \pjs{} share falls to 5 of 27, against 49 of 533 in other software and 11 of 855 in firmware. These come from the raw screen without keys that are not modules or were back within a day. Lines measure the size of the change, and the effort behind it isn't visible.

\bmhead{The size of the batch} The three purges are the largest removals in the set, with 61, 81 and 143 adapters. Under the published rules of Table~\ref{tab:script} no other project removed 50 modules in one commit, so nothing here shows what a batch of that size does elsewhere. Batches of 10 to 49 brought back 2 of 37 in \pjs{} and 10 of 439 in the others. Nine of those ten are Camel 3.0 components whose name went to a new implementation. U-Boot comes nearest in kind. It published a schedule for moving to its driver model, with a release named as the deadline for each subsystem \citep{ubootmigration}, and then deleted boards that had not moved. Four of its merges between 2019 and 2022 removed 100 boards, and two came back. One of the two was a removal reversed the same day.

\subsection{Differences that cannot be tested here}

\bmhead{The vendor's commercial stake} If vendors return because their presence earns them business, ecosystems built on vendor connectors should show returns too. The nine vendor-integration monorepos were chosen on that criterion, and they show 4 returns in 187 removals. But only 6 of the 187 were for a rule the vendor could have met, and 2 of those 6 returned. These projects show that vendor modules can leave for good. They don't show what a purge would do.

\bmhead{The tree as the only channel} A bidder that wants to reach publishers through the stock \pjs{} build has to be in the tree. The vendor monorepos, OpenTelemetry, Telegraf and Home Assistant all offer a removed module another way to ship, through a separate package, a custom build or a custom integration. I chose coreboot and U-Boot expecting them to have no such outlet, and about 1\% of their removed boards came back. That expectation was too simple. coreboot keeps removed boards on release branches, and chip vendors such as NXP and TI maintain their own U-Boot trees. None of the 16 is a clean test.

\bmhead{Notice before the removal} Owners who are warned can port in time or decide to let go. A script checked, in the tree just before each removal, whether the module's own documentation, its maintainer entry or the project's changelog and upgrade guides marked it as deprecated or due for removal. No adapter in the three purges carried such a mark. Among unmarked modules, 166 of 379 returned in \pjs{} and 74 of 1,970 elsewhere. But \pjs{} did give notice, in places the script does not read, and for 3.0 and 5.0 it named deletion as the consequence (Section~\ref{sec:rq3}). Its 1.0 rules were proposed in an issue opened in December 2016, almost a year before the release \citep{prebid891}. The list of functions that 3.0 would drop was public 15 weeks ahead \citep{prebid4118}, and the 5.0 requirements 30 weeks ahead \citep{prebid5966}. I have no measure of how many owners saw them, in \pjs{} or anywhere else.

\subsection{Who comes back inside \pjs{}}\label{sec:inside}

A purge deletes every adapter that has not been updated, whether its owner is thriving or gone. I looked for signs of a live owner in three places on the day of each purge.

The strongest is recent work on the adapter. With the same definition of activity as above, 102 of the 142 active adapters returned (72\%) and 52 of the 145 inactive ones (36\%). The direction is the same each time, at 34 of 57 against 1 of 5 for version 1.0, 29 of 34 against 19 of 48 for 3.0, and 39 of 51 against 32 of 92 for 5.0.

The second is code in \pbs{}, a second route into Prebid that the bidder has to build separately. Bidders with an adapter in the \pbs{} tree on the removal date returned in 29 of 34 cases, against 124 of 249 for the rest (Table~\ref{tab:presence}). On the same-code match it holds among firms with a single bidder code (17 of 18 against 69 of 168) and disappears among firms with two or three (9 of 13 against 50 of 71). Code can also outlast the business behind it. Of the 81 adapters counted as dead in the 12.0 audit, 27 still have code in \pbs{}.

\begin{table}[!tb]
\centering
\small
\caption{Return of \pjs{} adapters removed by the project, by whether the bidder had an adapter in the \pbs{} tree on the removal date. The first pair of columns matches the same bidder code, the second any code of the same firm. The total includes three removals at later releases, none of which returned. One removal with less than a year of follow-up is left out.}
\label{tab:presence}
\begin{tabular}{lrrrr}
\toprule
& \multicolumn{2}{c}{Same bidder code} & \multicolumn{2}{c}{Same firm} \\
\cmidrule(lr){2-3}\cmidrule(l){4-5}
Removed in & Present & Absent & Present & Absent \\
\midrule
\tablepresence
\bottomrule
\end{tabular}
\end{table}

The third comes from outside Prebid. Publishers list the companies allowed to sell their ad space in a public file, ads.txt \citep{iabadstxt}, and the Internet Archive keeps old copies. A script read archived files of 92 popular news and sports sites and kept those captured in the 200 days up to a purge that named at least three ad systems. That leaves 17, 17 and 39 sites for versions 1.0, 3.0 and 5.0. It matched the bidder code against the name in each ad system's domain. Adapters named by at least one site returned after 35 of 52 removals (67\%), the rest after 118 of 233 (51\%). Publishers are slow to delete old lines, so this is a loose sign, and it is the weakest of the three.

\begin{table}[!tb]
\centering
\small
\caption{Odds ratios for the return of an adapter removed in one of the three purges, from one logistic regression with release held fixed. It covers 280 of the 287 script-counted removals, 153 of them followed by a return. The other seven were not project removals in the curated table. The intervals ignore that three commits made all the removals.}
\label{tab:model}
\begin{tabular}{lrr}
\toprule
Factor & Odds ratio & 95\% interval \\
\midrule
\tablemodel
\bottomrule
\end{tabular}
\end{table}

Table~\ref{tab:model} puts the signs together, with the release held fixed. Recent activity and code in \pbs{} go with a return, longer adapters returned less often, and neither age nor the ads.txt listing adds much once the others are in. Only three commits made all of these removals, so the intervals, which treat each removal as independent, are too narrow. I read the table as a description of who came back.

Even the adapters with none of these signs came back often. Of the 120 with no small commit in the year before, no code in \pbs{} and no ads.txt listing, 39 returned (33\%). Among modules elsewhere that were inactive by the same measure it was 3.6\%.

\subsection{Why the cause stays open}

My reading is that returns on this scale need a rule that deletes modules still in use, and owners who lose enough by the absence to do the repair. I can't see either directly. Recent commits are a stand-in for use. The loss I assume from how header bidding works, where the browser sends no request to a bidder whose adapter is missing. Release practice may matter as much. \pjs{} removed the adapters and shipped, while Camel put four of its six back before the release was final.

Table~\ref{tab:rule} adds one piece for \pjs{}. The announcements left most of the affected adapters unchanged, so each release met owners who had yet to act. That explains little, since few modules come back in other projects that delete for a missed rule.

\looseness=-1 No other project in this set combines purges of this size, vendor modules and a stock build that leaves them out. That makes the combination my leading candidate, and it also means that I cannot separate it from anything else peculiar to \pjs{}.

\FloatBarrier
\section{Discussion}\label{sec:discussion}

\subsection{For researchers}

A removal in the history shows that a component was deleted. Whether it is gone is a second question, and the history usually holds the answer. Count the returns before reading a first-exit curve as presence. The check takes the exits, the later entries and one age. At that age, count the modules that have been removed and are back. If there are hardly any, as in the 16 other ecosystems measured here, the Kaplan-Meier curve is also a fair description of what is in the tree, and the paper can say so in a sentence. If there are many, the curve still says how long a component goes without being removed, and presence has to be counted or modeled separately.

\looseness=-1 Mass events deserve the same care. \pjs{} has 330 exits, and 285 of them come from three commits. Module-level intervals would have hidden that the gap rests on three decisions by one project.

\subsection{For maintainers of in-tree ecosystems}

\looseness=-1 Deleting non-compliant modules at a major release got about half of them back in \pjs{}, most within a year, and at least 83 of the 153 returns came from people who had worked on the adapter before. The other half stayed out. The price is a release that ships without modules some of its users may rely on, for a median of two months for those that return. U-Boot also set deadlines and got about 1\% of its boards back. Before the merge, a project can check how many of the modules on its list had a commit of their own in the past year. Over the three purges that one check separated a return share of 72\% from one of 36\%.

\subsection{For vendors}

\looseness=-1 For a bidder the deletion can be an outage. A publisher that upgrades to a stock build gets a library without the adapter, and the browser stops calling that bidder on those pages until the adapter is back and the publisher upgrades again. A bidder that is also live in Prebid Server can still be reached through it. Half of the returns took 61 days or longer. The oldest visible commit of the port came a median of 40 days after the deletion, and the merge a median of 12 days after that.

\section{Threats to validity}\label{sec:threats}

\bmhead{Construct} A module re-added under a new name is missed as a return. The unreturned exits were searched for near-identical names. At most three are plausible renames in the 11 screened ecosystems. In \pjs{} there are four similarly named successors within three years among the 171 unreturned exits, which would raise its return share by about one point. The unit also differs. A key is a file in \pjs{} and a directory in Airbyte, and a rename breaks some keys more easily than others.

\bmhead{Classification} Exit reasons come from text that is sometimes empty or generic, and Section~\ref{sec:reasons} says how many labels a second check changed. The return counts don't depend on the removal reasons, only on telling artifacts from real exits. Table~\ref{tab:script} gives them with no classification at all.

\bmhead{Clustering} The \pjs{} result comes from three releases of one project. The cluster bootstrap reflects that, but bootstrap inference is unreliable when clusters are few \citep{cameron2008bootstrap}, and here three clusters hold most of the exits. The leave-one-release-out range is the safer guide.

\bmhead{Measures in RQ4} \looseness=-1 Commits by maintainers and bots count as activity, a weak sign of a live vendor. \pbs{} presence rests on 34 removals, and firm size there counts every code a firm ever had, and an ads.txt line can outlive the company it names. Matching ads.txt by name also misses bidders whose ad-system domain differs from their bidder code. The reasons for removal are the labels of Section~\ref{sec:reasons}, and in the software projects outside \pjs{} only 104 removals carry the label for a missed rule. The notice check reads the tree only, so it misses warnings in issues, mailing lists or email.

\bmhead{Selection} I chose the 17 ecosystems, and they are no random sample of in-tree projects. Section~\ref{sec:selection} gives the order, and I report every one I counted.

\section{Open problems}\label{sec:open}

\begin{enumerate}
\item \emph{A second case.} Another project that deletes the code of many commercial vendors at once, and ships without it, would show whether \pjs{} is one of a kind. The scripts take a repository and a path rule, so testing a candidate is quick.
\item \emph{What an absence costs.} Vendor presence and seller lists say whether a company was around. Bid volume or revenue lost while an adapter was missing would say whether it had a reason to hurry, and an exchange or a publisher holds that data.
\item \emph{Archives that readmit.} CRAN and Debian testing remove and take back packages routinely. CRAN's numbers suggest that the distance between lasting and being listed is large there, and the same count at a fixed age would measure it.
\end{enumerate}

\section{Conclusion}\label{sec:conclusion}

Of the \pjs{} adapters that can be followed to age five, 36.3\% had never been removed and 61.5\% were in the library. A curve that ends at the first exit reports the first number and misleads anyone who takes it for the second. In 16 other in-tree ecosystems the two nearly coincide, because 35 of 1,625 removals were followed by a return, against 159 of 330 in \pjs{}. The difference comes from three releases that deleted adapters for missing a new rule, and without them \pjs{} looks like the rest. The contrast holds at equal activity, module size and reason for removal, so its cause stays open. A study of a project's own tree should count how many are back.

\backmatter

\section*{Statements and Declarations}

\bmhead{Funding} This research received no funding.

\bmhead{Competing interests} The author works in advertising technology and has no competing interest.

\bmhead{Ethics} The study uses public repository histories and pull-request pages. I contacted no one and ran no experiment on people. Following published guidance on the ethics of mining repositories \citep{gold2022ethics}, the dataset leaves out author names and logins, masks names credited in commit messages, and removes every email address, keeping at most its domain.

\bmhead{Data and code availability} The event tables for all 17 ecosystems, the curated exit reasons, the return table, the selection rules, and the scripts that build every table and figure of results are archived on Zenodo \citep{chaudhary2026data}.

\FloatBarrier
\setcounter{bodyfigure}{\value{figure}}
\setcounter{bodytable}{\value{table}}
\begin{appendices}
\renewcommand{\thefigure}{\arabic{figure}}
\renewcommand{\thetable}{\arabic{table}}
\setcounter{figure}{\value{bodyfigure}}
\setcounter{table}{\value{bodytable}}
\setlength{\intextsep}{12pt plus 2pt minus 4pt}
\section{The comparison on the raw screen}\label{app:raw}

Table~\ref{tab:raw} repeats Table~\ref{tab:curated} with no curation. Renames, restructures and helper folders therefore appear as exits and sometimes as returns.

\begin{tableorg}[h!]
\centering
\footnotesize
\caption{Raw screen, all 17 ecosystems. Columns as in Table~\ref{tab:curated}.}
\label{tab:raw}
\setlength{\tabcolsep}{1.5pt}%
\begin{tabular*}{\linewidth}{@{\extracolsep{\fill}}lrrrrrrrr@{}}
\toprule
& & & & & \multicolumn{4}{c}{At five years} \\
\cmidrule(l){6-9}
Ecosystem & Keys & Exits & Returned & \% & \shortstack[r]{First-exit\\survival} & \shortstack[r]{In\\tree} & \shortstack[r]{Return\\gap} & \shortstack[r]{Final-exit\\gap} \\
\midrule
\tableraw
\bottomrule
\end{tabular*}
\end{tableorg}
\FloatBarrier

\section{Head commits}\label{app:heads}

Table~\ref{tab:heads} pins each history to a commit. Replaying the events gives the module set at each commit. The curated \pjs{} table was built a day before the raw screen, and no adapter entered or left in between.

\begin{tableorg}[h!]
\centering
\footnotesize
\caption{Head commit of each repository, on GitHub. Modules are the keys of the raw screen present in the tree at that commit, before helper folders and other keys that are not modules are taken out.}
\label{tab:heads}
\setlength{\tabcolsep}{1.5pt}%
\begin{tabular*}{\linewidth}{@{\extracolsep{\fill}}llllr@{}}
\toprule
Ecosystem & Repository & Date & Commit & Modules \\
\midrule
\tableheads
\bottomrule
\end{tabular*}
\end{tableorg}
\FloatBarrier

\section{Concentration in \pjs{} code}\label{app:concentration}

\begin{figure}[h!]
  \centering
  \includegraphics[width=\linewidth]{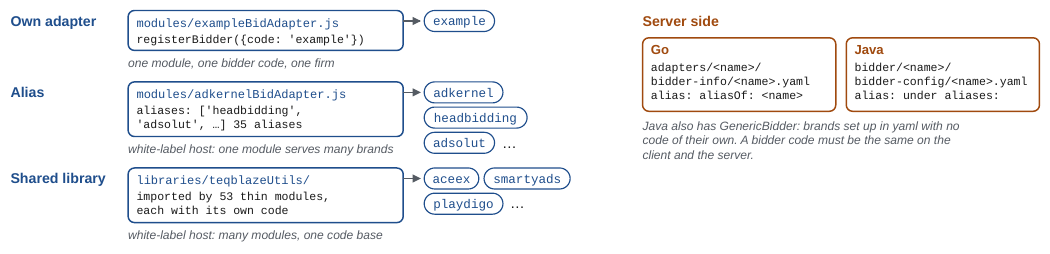}
  \caption{The code units behind a bidder code in \pjs{} and \pbs{}.}
  \label{fig:units}
\end{figure}

\looseness=-1 \pjs{} is far more concentrated by the firm whose code an adapter runs than by the brand it bids for. At the head of the main line there are 806 bidder codes, counting an alias once for each module that declares it. The four largest brands hold 3\% of them, and the four largest code hosts hold 20\%. With white-label vendors one module can serve many brands (Figure~\ref{fig:units}).

\FloatBarrier

\end{appendices}

\clearpage
\bibliography{refs}

\end{document}